\documentclass[aps,prl,twocolumn,10pt,showpacs,floatfix,superscriptaddress]{revtex4-2}
	\usepackage{graphicx}
	\usepackage{graphics}
	\usepackage{amsmath}
	\usepackage[usenames]{color}
	\usepackage{verbatim}
	\usepackage{braket}	
	\usepackage{cases}
\usepackage[breaklinks=true,colorlinks=true,linkcolor=blue,urlcolor=blue,citecolor=blue]{hyperref}
	
	\newcommand{\be}{\begin{equation}}
	\newcommand{\ee}{\end{equation}}
	\newcommand{\bea}{\begin{eqnarray}}
	\newcommand{\eea}{\end{eqnarray}}
	
\begin{document}
\title{Large deviations in product-kernel aggregation: instantons, ensemble inequivalence and gel nucleation}

\author{R. Goutham}
\email{gouthamr@imsc.res.in}
\affiliation{The Institute of Mathematical Sciences, C.I.T. Campus,
	Taramani, Chennai 600113, India}
\affiliation{Homi Bhabha National Institute, Training School Complex, Anushakti Nagar, Mumbai 400094, India}

\author{R. Rajesh}
\email{rrajesh@imsc.res.in}
\affiliation{The Institute of Mathematical Sciences, C.I.T. Campus,
	Taramani, Chennai 600113, India}
\affiliation{Homi Bhabha National Institute, Training School Complex, Anushakti Nagar, Mumbai 400094, India}

\author{V. Subashri}
\email{subashriv@tifrh.res.in}
\affiliation{Tata Institute of Fundamental Research, Hyderabad, Telangana, 500046, India}

\author{Oleg Zaboronski}
\email{olegz@maths.warwick.ac.uk}
\affiliation{Mathematics Institute, University of Warwick, Gibbet Hill Road, Coventry CV4 7AL, United Kingdom}

\date{\today}
		
\begin{abstract}
Using a path integral, we derive the exact large deviation function (LDF) of the particle number in product-kernel aggregation and the instantons that realize rare fluctuations. Along the instanton, the gel nucleates dynamically, and the cluster-mass distribution and gel fraction are obtained in closed form. The LDF is non-convex, and its singularities give the complete phase diagram, which differs from that inferred from exponential moments, demonstrating ensemble inequivalence between the fixed-number (canonical) and fluctuating-number (grand-canonical) ensembles.
\end{abstract}

\maketitle
		
Unlike equilibrium statistical mechanics, with its  vast collection of tractable models, exactly solvable interacting nonequilibrium systems with infinitely many degrees of freedom are exceedingly rare. Consequently, even elementary questions about large deviations lack precise answers. Although even the convex envelope of the large-deviation function is usually hard to compute, can one go beyond it and obtain the complete function, including its non-convex parts? Can one identify the optimal trajectories (instantons) that realize rare events? Does ensemble inequivalence, familiar from systems with long-range non-additive interactions, extend to nonequilibrium dynamics~\cite{chetrite2013nonequilibrium,chetrite2015nonequilibrium,cohen2012phase}?

Irreversible aggregation is a simple paradigm of nonequilibrium dynamics, describing phenomena ranging from cloud formation~\cite{falkovich2002acceleration,pruppacher2012microphysics}  and aerosol dynamics~\cite{williams1988unified} to blood coagulation~\cite{guria2009mathematical}, planetary rings~\cite{brilliantov2015size,connaughton2018stationary}, and fracture~\cite{pineau2016failure}. The Smoluchowski coagulation
equation~\cite{Smoluchowski1918VersuchEM,leyvraz2003scaling,WATTIS20061,aldous1999deterministic,krapivsky2010kinetic} is the standard description of the collective behaviour arising from irreversible aggregation. This deterministic mean-field equation depends on the physical process only through the collision kernel, which encodes transport, cluster morphology and inter-particle interactions. Beyond this deterministic description, typical number fluctuations have also been characterized~\cite{van1987fluctuations,van1987fluctuations02}.

Among the infinitely many possible kernels, the product kernel (collision rate proportional to the product of masses) occupies a unique position. Product kernel aggregation is the canonical model of gelation, exhibiting a finite-time sol–gel transition at which a macroscopic cluster emerges and the Smoluchowski description ceases to conserve mass. Remarkably, it is exactly equivalent to the evolution of connected components in Erd\H{o}s--R\'enyi random graphs~\cite{andreis2021large,andreis2023large} and, via the Fortuin–Kasteleyn representation, to the mean-field Potts model~\cite{engel2004large,bollobas1996random}. Although its typical behaviour is now understood in detail~\cite{lushnikov2006gelation,lushnikov2004sol,lushnikov2005exact,lushnikov2012supersingular,lushnikov2013postcritical,fronczak2018exact,lepek2026mini,fronczak2019coagulation}, an exact theory of its rare fluctuations has remained elusive. Large-deviation theory provides the natural thermodynamic framework for these fluctuations~\cite{touchette2009large}. The complete large-deviation function (LDF), including its non-convex regions, reveals phase transitions obscured by the convex envelope and makes it possible to address ensemble equivalence directly.

In this Letter, we answer all three questions for the product kernel. Using a path-integral formulation, we derive the LDF for particle-number fluctuations and the cluster-size distribution and gel fraction along the corresponding instanton trajectories. The LDF is non-convex. We show that the phase diagram obtained from the singularities of the LDF  differs fundamentally from the phase diagram obtained from exponential moments, demonstrating ensemble inequivalence between the fixed-particle-number and grand-canonical descriptions. To our knowledge, this is the first complete fluctuation theory for  a gelling aggregation process.

\textit{Model}: We study the Marcus-Lushnikov model of mass conserving binary aggregation ~\cite{marcus1968stochastic,lushnikov1973evolution}. The system state is defined by the cluster mass distribution with strictly conserved total mass $M$. We consider the product kernel, where clusters of mass $m_1$ and $m_2$ merge at rate $m_1 m_2$. Starting with the monodisperse initial condition, \textit{i.e.}, $M$ monomers, we focus on the probability $P_M(N_f, t_f)$ that exactly $N_f$ particles survive at time $t_f$. In the thermodynamic limit $M\to \infty$ with scaled time $\tau=Mt$ and scaled particle number $\phi=N/M$ held fixed, $P_M(N_f, t_f)$ is described by the LDF $f(\phi_f,\tau_f)$~\cite{rajesh2024exact,rajesh2025exact,dandekar2023monte}:
\begin{equation}
	\lim_{M \to \infty}\frac{-\ln P_M(M \phi_f, \tau_f/M)}{M} = f(\phi_f, \tau_f).
\end{equation}

The convex envelope of the LDF (CELDF) was obtained by solving for the exponential moment where $N_f$ is allowed to fluctuate (grand canonical). The singularities of the CELDF reveal a rich phase diagram with three phases: no gel, gel and a coexistence region associated with the non-convexity~\cite{goutham2026probabilities}. However, this approach neither yields the instanton trajectories nor captures the non-convex branch of the LDF. Here, we work  in the canonical ensemble with fixed $N_f$.

\textit{Action and Euler--Lagrange (EL) equations}: Using the Doi-Peliti-Zeldovich-Ovchinnikov formalism~\cite{doi1976second,doi1976stochastic,peliti1985path,ovchinnikov1978role} we recast the master equation as a Schrödinger-like equation with an effective Hamiltonian $H=H_0+\hat{M}^2/2$, where $\hat{M}=\sum_{k=1}^{\infty}k a_k^\dagger a_k$ is the total mass operator and $a_k^\dagger$, $a_k$ are creation and annihilation operators satisfying $[a_k, a_n^\dagger]=\delta_{k,n}$. Since the initial state is an eigenstate of $\hat{M}$ with eigenvalue $M$, the operator $\hat{M}^2$  yields the numerical factor $e^{-M^2 t_f/2}$ in~\cite{rajesh2024exact,goutham2026probabilities}
\begin{equation}
	\label{probability}
	P_M(N_f,t_f)=\frac{e^{-\frac{M^2t_f}{2}}}{N_f!}\langle 0 \vert \left(\sum_{k=1}^{M}a_k\right)^{N_f} \!\! \!\!e^{-H_0 t_f} a_1^{\dagger M} \vert 0 \rangle,
\end{equation}
where $H_0=-\frac{1}{2}\sum_{k,l=1}^{\infty}kl a_{k+l}^\dagger a_k a_l-\frac{1}{2}\sum_{k=1}^{\infty}k^2 a_k^\dagger a_k$.

A key step is to resolve the measurement operator $\left(\sum a_k\right)^{N_f}$ into sol ($k\sim M^0$) and gel ($k\sim M$) sectors. Following Lushnikov~\cite{lushnikov2004sol}, we retain only the zero and one-gel contributions, as multiple gels coalesce instantaneously leading to subleading corrections to the LDF. A rigorous treatment of multi-gel contributions will be presented elsewhere.

Introducing coherent states, we obtain  the path integral over forward ($z$) and response ($\tilde{z}$) fields to be~\cite{rajesh2024exact},
\begin{equation}
	\label{path-integral}
	\begin{split}
		&P_M(\phi_f,\tau_f)=e^{-M\left[\frac{\tau_f}{2}+\phi_f \ln \phi_f-\phi_f\right]} \int \mathcal{D}[z_m]\mathcal{D}[\tilde{z}_m]\\  &\times \Big[e^{-MS_0(z_m,\tilde{z}_m)}
		+\int d\beta_fe^{-MS_1(z_m,\tilde{z}_m,\beta_f)}\Big],
	\end{split}
\end{equation}
where $\tau_f=Mt_f$, $\phi_f=N_f/M$, and
$S_0$ and $S_1$ are actions for the zero and one gel sectors respectively, and $M\beta_f$ is the gel mass at $\tau_f$. The two actions combine into a single action $S(\{z_m,\tilde{z}_m\},\beta_f)$ given by
\bea
		&&S\! \!=\! \int_{0}^{\tau_f} \!\!\!d\tau \sum_m \tilde{z}_m
		\left[\dot{z}_m-\sum_{k=1}^{\infty} \frac{k(m-k)}{2}z_k z_{m-k}-\frac{m^2z_m}{2M}\right]  \nonumber \\
		&&+1\!-\!\ln\tilde{z}_1(0) 
		-\phi_f\ln \!\!\sum_{m\sim M^0}z_m(\tau_f)
		-M^{-1} \ln z_{\beta_fM}(\tau_f) \label{action-one-gel}
\eea
with the last term in Eq.~\eqref{action-one-gel} accounting for the gel contribution (see~\cite{gouthamsupp} for more details). Treating $\beta_f$ as a free parameter, the dominant gel mass is determined by minimizing $S$ with respect to $\beta_f$.

Variation of the action yields the EL equations:
\begin{eqnarray}
	\frac{dz_m}{d\tau}&=&\frac{1}{2} \sum_{k=1}^{m-1} k(m-k)z_k z_{m-k}+\frac{m^2 z_m}{2M} \label{zm-el},\\
	\frac{d\tilde{z}_m}{d\tau}&=&-\sum_{k=1}^\infty mk \tilde{z}_{m+k}z_k-\frac{m^2 \tilde{z}_m}{2M}, \label{ztilde-el}
\end{eqnarray}
with the boundary conditions
\begin{equation}
	\begin{split}
		&z_m(0)\tilde{z}_m(0)=\delta_{m,1},\quad \tilde{z}_{\beta_f M}(\tau_f)z_{\beta_f M}(\tau_f)=M^{-1},\\
		&\tilde{z}_m(\tau_f)=\frac{\phi_f}{\sum_{k\sim M^0}z_k(\tau_f)},\quad \text{$m \sim M^0$}.
	\end{split}
	\label{bc}
\end{equation}
Evaluating the action~\eqref{action-one-gel} on the saddle-point trajectory and using Eq.~\eqref{zm-el} to eliminate the bulk integral reduces $S$ to boundary terms:
\begin{equation}
		S=1+\ln z_1(0)-\phi_f \ln\!\!\!\sum_{m\sim M^0}\!\!\!\! z_m(\tau_f)
		-\frac{\ln z_{\beta_fM}(\tau_f)}{M}. 
	\label{action-final}
\end{equation}

Two features allow us to determine the action completely. First, since the action in
Eq.~\eqref{action-one-gel} is linear in $\tilde{z}$, the EL equation for
$z_m$ is closed: the rare-event constraint enters only through the constant
$z_1(0)$ and the boundary condition on $\tilde{z}_m$ at $\tau_f$. Second,
the action in Eq.~\eqref{action-final} involves only $z_m$ and $z_1(0)$, so
the LDF follows without solving for the response field, which is needed
only for the instanton solution (below).

\textit{Solution for $z_m$}: Equation~\eqref{zm-el} is a nonlinear recursion in $m$ that can be linearized via a Cole-Hopf transformation, exploiting the multiplicative structure of the product kernel~\cite{rajesh2024exact,goutham2026probabilities}: 
\begin{equation}
	z_m(\tau)\!=\! [M(e^{\tau/M} \!-\!1)]^{m-1} F_{m-1}(e^{\tau/M})e^{\frac{m\tau}{2M}}\frac{z_1(0)^m }{m!},
	\label{zmsolution}
\end{equation}
where $F$ are the Mallows--Riordan polynomials~\cite{mallows1968inversion,alsmeyer2023persistence}, which enumerate labeled rooted forests and arise naturally in the combinatorial structure of aggregation. For sol particles ($m\sim M^0$), we obtain 
\begin{equation}
	z_m(\tau)=\frac{\tau^{m-1}m^{m-2}[z_1(0)]^m}{m!}, \quad \text{$m \sim M^0$}.
	\label{zm-sol}
\end{equation}
For macroscopic clusters of mass $m=\alpha M$, we find $z_{\alpha M}\sim e^{Mh(\alpha,\tau)}$, where
\begin{equation}
	h(\alpha,\tau)=\frac{\alpha^2 \tau}{2}+\alpha+\alpha \ln \left[\frac{z_1(0)}{\alpha}(1-e^{-\alpha \tau})\right].
	\label{zm-gel}
\end{equation}
Deriving Eq.~\eqref{zm-gel} requires certain asymptotic behavior of the Mallows-Riordan polynomials: 
\begin{equation}
	\lim_{M \to \infty}\frac{1}{M}\ln \frac{F_M(e^{\tau /M})}{M!}=1+\frac{\tau}{2}+\ln \left(\frac{1-e^{-\tau}}{\tau}\right),
	\label{asym-mr}
\end{equation}
which we derive in  the Supplemental Material~\cite{gouthamsupp}.

For fixed $(\tau_f,\phi_f,\beta_f)$,  $z_1(0)$ is determined by mass conservation at $\tau_f$, $\sum_{k\sim M^0} k \, \tilde{z}_k(\tau_f) z_k(\tau_f) = 1 - \beta_f$. Using the boundary condition for $\tilde{z}_k(\tau_f)$ given by Eq.~\eqref{bc} yields $\phi_f \sum_{k\sim M^0}k z_k(\tau_f)=(1-\beta_f)\sum_{k\sim M^0}z_k(\tau_f)$.  Substituting $z_k$ from Eq.~\eqref{zm-sol} leads to (see~\cite{gouthamsupp} for details)
\begin{equation}
	z_1(0) = \frac{2(1-\phi_f-\beta_f)}{(1-\beta_f)\tau_f} \exp\left[\frac{-2(1-\phi_f-\beta_f)}{1-\beta_f}\right],
	\label{z1}
\end{equation}
valid for $\phi_f \geq 1/2$ when $\beta_f=0$ and otherwise $1-2\phi_f \leq\beta_f < 1-\phi_f$. Below the lower limit the sol would be supercritical, $(1-\beta_f)/\phi_f>2$, and the remaining mass must reside in more than one gel, which we do not consider.
The action $S(\phi_f,\tau_f,\beta_f)$ in Eq.~\eqref{action-final} can thus be calculated using Eqs.~\eqref{zm-sol},~\eqref{zm-gel},~\eqref{z1}.

\begin{figure}
	\includegraphics[width=\columnwidth]{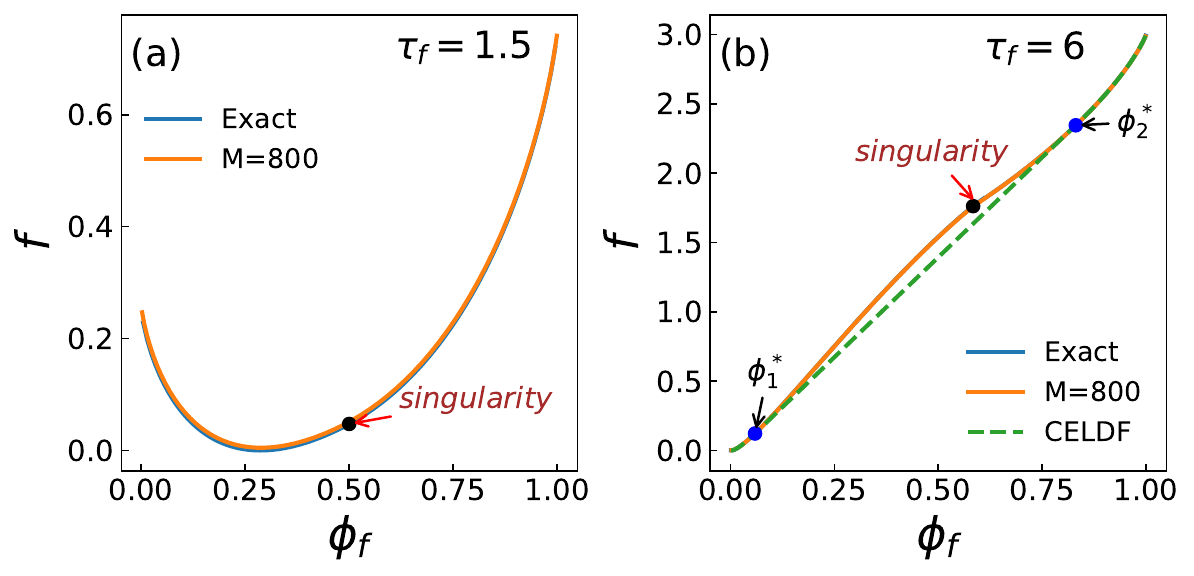}
	\caption{Comparison of the exact LDF $f(\phi_f,\tau_f)$ [Eq.~\eqref{ldf-final}] with the finite-$M$ integral formula in Ref.~\cite{goutham2026probabilities} when $M=800$, for (a) $\tau_f=1.5$ and (b) $\tau_f=6.0$. Arrow: singularity of the exact LDF. Dots at $\phi^{*}_1,\phi^{*}_2$:
singularities of the CELDF. Dashed: convex envelope.}
	\label{probability_integral}
\end{figure}

\textit{Exact LDF and phase diagram:} The physical gel mass, $\beta_f^*$ minimizes $S(\phi_f,\tau_f,\beta_f)$, \textit{i.e.}, $\left(\partial S/\partial \beta_f\right)_{\beta_f=\beta_f^*}=0$:
\begin{equation}
\frac{2(1 - \phi_f  -  \beta_f^*) }{(1-\beta_f^*)}  =\frac{\beta_f^*\tau_f }{e^{\beta_f^* \tau_f }\!-\! 1}.
	\label{betaf}
\end{equation}
For $\phi_f<1/2$ there is one root while for $\phi_f>1/2$ there are none or two, in the range of validity of
Eq.~(\ref{z1}). The smaller is a local maximum of $S$, therefore $\beta^*_f$ is the larger root, which replaces $\beta^*_f=0$ only if its action is lower. The exact LDF is obtained from the action at $\beta_f^*$, along with the entropic factor in Eq.~\eqref{path-integral}. Using Eq.~(\ref{betaf}), it simplifies to
\bea
&&f(\phi_f,\tau_f)=\frac{\tau_f}{2}+ \beta_f^* +\frac{(\beta_f^*)^2 \tau_f }{2} +\phi_f  \ln (1-\beta_f^* ) \nonumber \\
&& 
+ (1-\phi_f) \ln \frac{\beta_f^*}{(e^{\beta_f^* \tau_f }- 1) e}.
\label{ldf-final}
\eea
In the absence of a gel, the LDF  is $f= \tau_f/2 - (1-\phi_f) [1 - \ln (2(1-\phi_f)/\tau_f)]$~\cite{goutham2026probabilities}. Figure~\ref{probability_integral} shows excellent agreement between Eq.~\eqref{ldf-final} and the exact finite-$M$ integral expression of Ref.~\cite{goutham2026probabilities}, both when the LDF is convex ($\tau_f=1.5$) and when it is non-convex ($\tau_f=6$).

\begin{figure}
	\includegraphics[width=0.85\columnwidth]{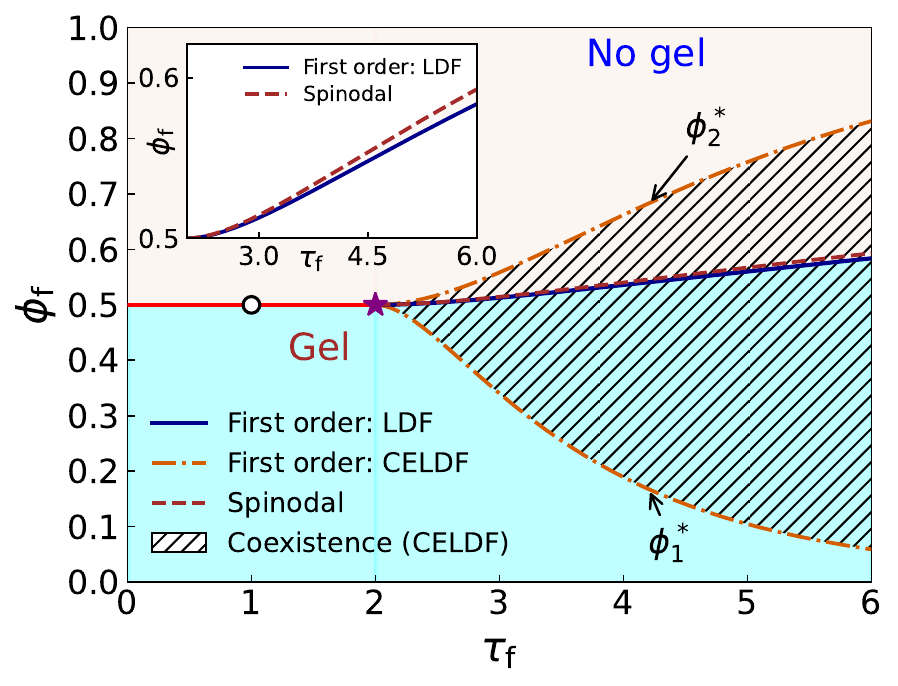}
	\caption{The $\phi_f$--$\tau_f$ phase diagram. Colour: gel (cyan) and no-gel (pink) phases. The continuous line at $\phi_f=1/2$ (solid red) is common to both ensembles. It terminates at the tricritical point $(2, 1/2)$
(star), giving way to first-order boundaries from the exact LDF, Eq.~(\ref{ldf-final}), (blue solid) and from the CELDF (orange dash-dotted), and to the spinodal curve (brown dashed). Hatching: the coexistence region $(\phi_1^*,\phi_2^*)$ of the CELDF. Black circle: typical gelation point $(1,1/2)$. Inset: enlargement of the first order line and the spinodal.
}
	\label{phasediagram}
\end{figure}

We now determine the phase diagram.  It is easy to check that a continuous transition occurs at $\phi_f=1/2$, characterized by the continuous vanishing of the optimal gel mass $\beta_f^*$. This continuous phase boundary terminates at $\tau_f=2$ because the leading term in $\beta_f^*$ in the action changes sign, giving way to a discontinuous phase boundary.  The first-order boundary is determined by the simultaneous conditions $f(\beta^*_f)=f(0)$ and Eq.~(\ref{betaf}).  The complete phase diagram is shown in Fig.~\ref{phasediagram}.   Near the tricritical point, the phase boundary obeys $\beta_f^* \approx (\tau_f-2)/4, \phi_f-1/2 \approx (\tau_f-2)^2/48$. We also determine the spinodal curve, which is characterised by $\beta_f^*$ being a double root of Eq.~\eqref{betaf}. Near the tricritical point the spinodal curve obeys $\beta_f^*\approx 3(\tau_f-2)/16, \phi_f-1/2 \approx3(\tau_f-2)^2/128$.

In our earlier grand canonical treatment~\cite{goutham2026probabilities}, the phase diagram was constructed from the singularities of the CELDF. The CELDF reproduces the continuous transition at $\phi_f=1/2$ for $\tau_f\leq2$ but for $\tau_f>2$, its singularities are the end points $\phi_1^*$, $\phi_2^*$ of the non-convex region (see the blue dots in Fig.~\ref{probability_integral}(b)), whereas the exact LDF~\eqref{ldf-final} develops its singularity strictly inside it (Fig.~\ref{probability_integral}(b)). The two ensembles therefore yield different first-order boundaries and coexistence structures,   a direct signature of ensemble inequivalence. Strikingly, unlike equilibrium systems, where inequivalence requires non-additive long-range interactions~\cite{barre2001inequivalence,campa2009statistical}, here, in a model without an energy function, it arises from the non-linear, path-dependent kinetics of aggregation and the nucleation of the gel along the instanton.

\textit{Solution for $\tilde{z}_m$ for  $(\phi_f,\tau_f) \in $ non-gelling regime}: In the non-gelling regime $(\beta_f^*=0)$, the second term in Eq.~\eqref{ztilde-el} vanishes. By making a suitable ansatz, we obtain the exact solution (see~\cite{gouthamsupp} for details),
\begin{equation}
	\tilde{z}_m(\tau)=\left[\frac{2(1-\phi_f)}{\tau_f}\right]^{m-1}\frac{e^{-2m(1-\phi_f)\tau/\tau_f}}{z_1(0)^m}.
	\label{ztilde-sol-nogel}
\end{equation}

The mass distribution of sol clusters per unit total mass, $n_m(\tau)=\tilde{z}_m(\tau)z_m(\tau)$ is then
\begin{equation}
	n_m(\tau)= \left[\frac{2(1-\phi_f)\tau}{\tau_f}\right]^{m-1} e^{-2m(1-\phi_f)\frac{\tau}{\tau_f}} \frac{m^{m-2}}{m!},
	\label{mass-dist-nogel}
\end{equation}
while, the total number density $\rho = \sum_m \tilde{z}_m(\tau)z_m(\tau)$ is given by $\rho = 1 - (1-\phi_f)\tau/\tau_f$, which is linear in $\tau$. $n_m$  can then be expressed in terms of $\rho$ as
\begin{equation}
	n_m(\rho) = \left[2(1-\rho)\right]^{m-1} e^{-2m(1-\rho)} \frac{m^{m-2}}{m!}.
	\label{mass-dist-rho}
\end{equation}
This distribution depends only on the number of collisions and is independent of the final time $\tau_f$ and final density $\phi_f$. Hence, in the non-gelling regime the mass distribution is the typical one at the same number of collisions. For the typical evolution, a continuous transition occurs at $(\tau_c,\phi_c) = (1, 1/2)$, where the mass distribution develops a power-law tail. 
Therefore, in the non-gelling regime a power-law distribution, and hence a continuous transition at the final time, requires $\rho(\tau_f) = \phi_f = 1/2$,
the continuous boundary of Fig.~\ref{phasediagram}. 

\textit{Solution for $\tilde{z}_m$ for  $(\phi_f,\tau_f) \in $ gelling regime}: When a gel is present,  for $m = \alpha M$, we find $\tilde{z}_{\alpha M}\sim e^{M\tilde{h}(\alpha,\tau)}$, where (see~\cite{gouthamsupp} for derivation)
\begin{equation}
\tilde{h}(\alpha,\tau)=\frac{\alpha^2 \tau}{2}  - C \ln\frac{C - \alpha}{C}  +\alpha \ln\frac{C-\alpha }{z_1(0) e^{1+\tau C}},
\label{ztilde-gel}
\end{equation}
where $C$ is a constant. The peak position of  $z_{\alpha M} \tilde{z}_{\alpha M}\sim e^{M(\tilde{h}+h)}$ determines the scaled gel mass along the trajectory (see~\cite{gouthamsupp} for details) to be
\begin{equation}
	\beta^*(\tau) = C + \frac{1}{\tau} W_0(-C\tau e^{-C\tau}),
	\label{gel-mass}
\end{equation}
where $W_0$ is the Lambert-$W$ function. Since $\beta^*(\tau_f)=\beta_f^*$, we obtain $C=\beta_f^*/(1-\exp[-\beta_f^* \tau_f])$. An important feature  is that the gel need not be present throughout the trajectory; instead it nucleates dynamically at  time $\tau_c=1/C$. For $\tau<\tau_c$, using $W_0(-C\tau e^{-C\tau})=-C\tau$, it is straightforward to obtain $\beta^*(\tau)=0$.
\begin{figure}
	\includegraphics[width=\columnwidth]{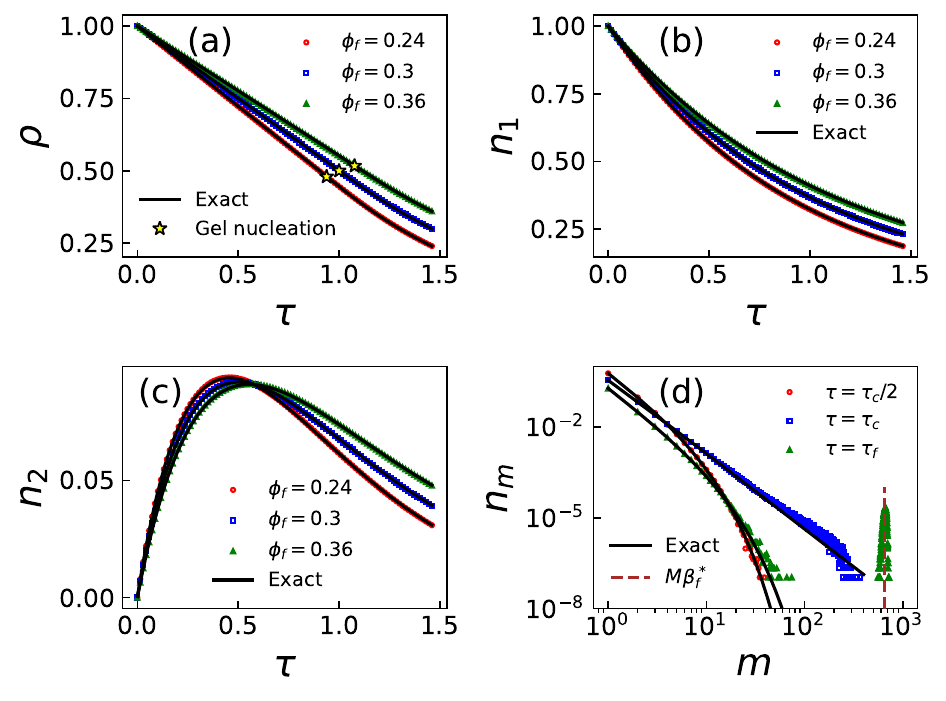}
	\caption{Comparison of the exact solution (lines) with Monte Carlo simulation data (symbols). All data are for final time $\tau_f = 1.46$,  $\phi_f = 0.24$, $0.3$, $0.36$ and $M = 1000$. (a) density $\rho(\tau)$; stars mark the gel-nucleation time $\tau_c = 1/C$. (b)~$n_1(\tau)$, (c)~$n_2(\tau)$. (d)~$n_m$ for $\phi_f = 0.24$ at three representative times, $\tau = \tau_c/2$, $\tau_c$, $\tau_f$. $M\beta_f^*$ is the theoretical gel mass.}
	\label{mass_dist}
\end{figure}

For sol particles ($k \sim M^0$), the evolution equation for $\tilde{z}_m$ is given by Eq.~\eqref{ztilde-el} with the second term set to zero. In the presence of a gel, the sum in Eq.~\eqref{ztilde-el} can be separated into contributions from the sol ($k\sim M^0$) and the gel ($k \sim M$). The contribution from the gel is peaked at $M \beta^*(\tau)$. We then obtain
\begin{equation}
	\frac{d\tilde{z}_m}{d\tau}=-m\sum_{k\sim M^0}kz_k \tilde{z}_{k+m}-m\beta^* e^{m\frac{\partial \tilde{h}}{\partial \alpha}\vert_{\beta^*}}.
	\label{ztilde-el-gel}
\end{equation}
In Eq.~\eqref{ztilde-el-gel},  the gel acts on the sol only through a time-dependent source term.

By making a suitable ansatz Eq.~\eqref{ztilde-el-gel} can be solved exactly (see~\cite{gouthamsupp} for details), yielding
\begin{equation}
	\tilde{z}_m = \left[\frac{C e^{-C\tau}}{z_1(0)}\right]^m + B\left[\frac{\Lambda e^{-\Lambda \tau}}{z_1(0)}\right]^m, \quad \text{$m\sim M^0,$}
	\label{ztilde-sol}
\end{equation}
where, using Eq.~(\ref{betaf}),  the constants $\Lambda$ and $B$ are determined by the boundary conditions to be
\begin{equation}
\Lambda=\frac{\beta_f^*}{e^{\beta_f^* \tau_f}-1}; \quad B= \frac{1-C}{\Lambda}.
	\label{c-condition2}
\end{equation} 
We note that the density $\rho_c$ at the gel nucleation time $\tau_c$ is $\rho_c=1-(C^2+B\Lambda^2)/(2C)$.

\textit{Mass distribution}: Having fully determined the instanton trajectory for arbitrary $(\tau_f,\phi_f)$ we can now extract the physical observables along the optimal path. The  mass distribution $n_m(\tau)=\tilde{z}_m z_m$  is obtained  from Eqs.~\eqref{zm-sol} and \eqref{ztilde-sol} to be:
\be
	n_m(\tau)
	=
	\frac{1}{\tau}\left[
	\left(C\tau e^{-C\tau}\right)^m
	+B
	\left(\Lambda\tau e^{-\Lambda\tau}\right)^m\right]\frac{m^{m-2}}{m!},
	\label{distribution}
\ee
which holds for all $\tau$.  Before nucleation ($\tau<\tau_c$) the gel is absent and $\tilde z_m$ obeys the linear no-gel Eq.~(\ref{ztilde-el}) with second term set to zero; the boundary conditions fix the relative weight $B$ of its two exponential solutions in Eq.~(\ref{ztilde-sol}). Hence $n_m(\tau)$ at density $\rho$ differs from the no-gel form, Eq.~(\ref{mass-dist-rho}), unless $B=0$, and the nucleation density $\rho_c$ is in general not $1/2$. At the transition time $\tau_c$, when the gel nucleates, the mass distribution in Eq.~\eqref{distribution} develops a power-law tail: $n_m \approx C m^{-5/2}/(\sqrt{2\pi}), m\gg 1$.

We test Eq.~(\ref{distribution}) against Monte Carlo simulations (see ~\cite{gouthamsupp} for details). At fixed $\tau_f = 1.46$ (typical particle fraction $\phi_{\mathrm{typ}}(\tau_f)=0.3$) and several $\phi_f$, the density $\rho(\tau) = \sum_m n_m(\tau)$ agrees excellently with the simulations [Fig.~3(a)]. The monomer and dimer densities [Figs.~3(b) and 3(c)] and the theoretical mass distribution at $\tau = \tau_c/2,\ \tau_c,\ \tau_f$ [Fig.~3(d)] are likewise consistent with the numerical data. For $\tau \neq \tau_c$, $n_m$ is cut off exponentially, and for $\tau>\tau_c$, a gel is present.

\textit{Conclusion:} We have developed an exact fluctuation theory for the particle number in product-kernel aggregation. Through the equivalence with Erd\H{o}s--R\'enyi graphs and the Fortuin–Kasteleyn representation of the mean-field Potts model~\cite{andreis2021large,andreis2023large,engel2004large,bollobas1996random}, the
inequivalence found here carries over to that model: a fixed number of clusters (the exact LDF) and a
fugacity $q$ per cluster (the CELDF) give different first-order boundaries. The same techniques also yield the probability of $N_k$  clusters of any mass $k$, including $k \propto M$, and of two gels (details will be presented elsewhere).

%
\end{document}


\title{Large deviations in product-kernel aggregation: instantons, ensemble inequivalence and gel nucleation}

\author{R. Goutham}
\email{gouthamr@imsc.res.in}
\affiliation{The Institute of Mathematical Sciences, C.I.T. Campus,
	Taramani, Chennai 600113, India}
\affiliation{Homi Bhabha National Institute, Training School Complex, Anushakti Nagar, Mumbai 400094, India}

\author{R. Rajesh}
\email{rrajesh@imsc.res.in}
\affiliation{The Institute of Mathematical Sciences, C.I.T. Campus,
	Taramani, Chennai 600113, India}
\affiliation{Homi Bhabha National Institute, Training School Complex, Anushakti Nagar, Mumbai 400094, India}

\author{V. Subashri}
\email{subashriv@tifrh.res.in}
\affiliation{Tata Institute of Fundamental Research, Hyderabad, Telangana, 500046, India}

\author{Oleg Zaboronski}
\email{olegz@maths.warwick.ac.uk}
\affiliation{Mathematics Institute, University of Warwick, Gibbet Hill Road, Coventry CV4 7AL, United Kingdom}

\date{\today}

\begin{center} \bf{Supplemental Material}
\end{center}
\maketitle

\beginsupplement
\section{Derivation of action}
We describe the methodology used to derive the action corresponding to the probability of interest, $P_M(N_f,t_f)$ from the master equation. Let $\vec{N}(t)=\{N_1(t),N_2(t)...N_M(t)\}$ be an $M-$ dimensional vector, where $N_i(t)$ denotes the number of clusters with mass $i$ at time $t$. The probability of a system being in configuration $\vec{N}$, denoted by  $P(\vec{N},t)$, evolves according to the master equation:
\begin{equation}
	\begin{split}
		&\frac{dP(\vec{N},t)}{dt}=\frac{1}{2}\sum_{i,j}i j \Big[(N_i+1+\delta_{i,j})(N_j+1)
		 P(\vec{N}+I_i+I_j-I_{i+j})-N_i(N_j-\delta_{i,j})P(\vec{N})\Big],
	\end{split}
	\label{master}
\end{equation}
Using the Doi-Peliti-Zeldovich-Ovchinnikov formalism, we first express $P(\vec{N},t)$ as a path integral.

The number of particles of mass $i$, $N_i$, is denoted as the eigenvalue of a number operator $\hat{N}_i=a_i^\dagger a_i$ acting on a state $\vert \vec{N} \rangle=\vert N_1,N_2,...N_M \rangle$,
\begin{equation}
	\hat{N}_i \vert \vec{N} \rangle=N_i  \vert \vec{N} \rangle.
\end{equation}
The annihilation and creation operators obey the canonical commutation relation $[a_m,a_n^\dagger]=\delta_{m,n}$ and have the following properties
\begin{align}
	\label{ai}
	a_i \vert \vec{N} \rangle &= N_i \vert \vec{N}-I_i \rangle, \\
	\label{ai-dagger}
	a_i^\dagger \vert \vec{N} \rangle &= \vert \vec{N}+I_i \rangle, 
\end{align}
where $I_i$ denotes the change in $\vert \vec{N}\rangle$ through the increase or decrease of the number of clusters of mass $i$ by $1$. The normalization condition is given by
\begin{equation}
	\langle \vec{M} \vert \vec{N} \rangle=\vec{N}!\delta_{\vec{M},\vec{N}}.
\end{equation}
Consider the state vector $\vert \psi(t) \rangle$:
\begin{equation}
	\vert \psi(t) \rangle=\sum_{\vec{N}}P(\vec{N},t) \vert \vec{N} \rangle.
	\label{state}
\end{equation}
Multiplying both sides of the master equation by $\vert \vec{N} \rangle$ and summing over all configurations $\vec{N}$ we obtain an evolution equation for $\vert \psi(t) \rangle$, which using the properties of annihilation and creation operators can be written as
\begin{equation}
	\frac{d \vert \psi(t) \rangle}{dt}=-H(\{a_i^\dagger,a_i\})\vert \psi(t) \rangle,
	\label{schr}
\end{equation}
where the Hamiltonian $H$ is
\begin{equation}
	H(\{a_i^\dagger,a_i\})=-\frac{1}{2}\sum_i \sum_j ij\left(a_{i+j}^\dagger-a_i^\dagger a_j^\dagger\right)a_i a_j.
\end{equation}
The solution of Eq~\eqref{schr} is 
\begin{equation}
	\vert \psi(t) \rangle =e^{-Ht}\vert \psi(0) \rangle.
\end{equation}
At time $t=0$, there are $M$ particles of mass $1$, i.e, $\vert \psi(0) \rangle =a_1^{\dagger M} \vert 0 \rangle$. Multiply both sides of Eq.~\eqref{state} by $\langle \vec{N} \vert$ and using the result $\langle \vec{M} \vert \vec{N} \rangle=\vec{N}!\delta_{\vec{M},\vec{N}}$ we obtain
\begin{equation}
	P(\vec{N},t)=\frac{\langle \vec{N} \vert \psi(t) \rangle}{\vec{N}!},
\end{equation}
where $\vec{N}!=N_1! N_2! ...N_M!$.
Thus, $P_M(N_f,t_f)$ can be written as
\begin{equation}
	P_M(N_f,t_f)=\sum_{\vec{N}}\langle 0 \vert \left(\prod_{i=1}^{M}\frac{a_i^{N_i}}{N_i!}\right)\delta \left(\sum_{\vec{N}}N_i-N_f\right) \vert \psi(t_f) \rangle.
\end{equation}
Multiplying and dividing by $N_f!$, and using multinomial theorem we obtain
\begin{equation}
	P_M(N_f,t_f)=\frac{1}{N_f!} \langle 0 \vert \left(\sum_{k=1}^{M}a_k\right)^{N_f} e^{-Ht_f}a_1^{\dagger M} \vert 0 \rangle.
	\label{std}
\end{equation}
The effective Hamiltonian $H$ can be written in terms of mass operator as
\begin{equation}
	H=H_0+\frac{1}{2}\hat{M}^2,
\end{equation}
where 
\begin{eqnarray}
	\hat{M}&=& \sum_{m=1}^{\infty} ma^\dagger_m a_m ,\\
	H_0&=&-\frac{1}{2}\sum_{k,l=1}^{\infty}kl a_{k+l}^\dagger a_k a_l-\frac{1}{2}\sum_{k=1}^{\infty}k^2 a_k^\dagger a_k .
\end{eqnarray}
An explicit calculation shows that $[H_0,\hat{M}]=0$. Therefore,
\begin{equation}
	e^{-Ht}=e^{-H_0t}e^{-\frac{1}{2}\hat{M}^2t}.
	\label{evol}
\end{equation}
Substituting Eq.~\eqref{evol} for $e^{-Ht}$ in Eq.~\eqref{std} and using the fact that the state $a_1^{\dagger M} \vert 0 \rangle$ is an eigenstate of the mass operator $\hat{M}$ with the eigenvalue $M$ we obtain
\begin{equation}
	\label{supp:probability}
	P_M(N_f,t_f)=\frac{e^{-\frac{M^2t_f}{2}}}{N_f!}\langle 0 \vert \left(\sum_{k=1}^{M}a_k\right)^{N_f} \!\! \!\!e^{-H_0 t_f} a_1^{\dagger M} \vert 0 \rangle,
\end{equation}

A key step is to resolve the measurement operator $\left(\sum a_k\right)^{N_f}$ into sol ($k\sim M^0$) and gel ($k\sim M$) sectors. The measurement operator, after binomial expansion then becomes
\begin{equation}
	\begin{split}
		\left(\sum_{k\sim M^0}a_k+\sum_{k\sim M}a_k\right)^{N_f}&=\left(\sum_{k\sim M^0}a_k\right)^{N_f}+N_f\left(\sum_{k\sim M^0}a_k\right)^{N_f-1}\left(\sum_{k\sim M}a_k\right)\\
		&+\frac{N_f(N_f-1)}{2}\left(\sum_{k\sim M^0}a_k\right)^{N_f-2}\left(\sum_{k\sim M}a_k\right)^2+\dots
	\end{split}
	\label{measurment}
\end{equation}
In Eq.~\eqref{measurment}, the first term corresponds to the no-gel sector, the second term to one gel sector, the third term to two gel sectors, and so on. We retain only the zero and one-gel contributions. Equation~\eqref{supp:probability} then becomes
\begin{equation}
	P_M(N_f,t_f)=\frac{e^{-\frac{M^2t_f}{2}}}{N_f!}\left[\langle 0 \vert \left(\sum_{k\sim M^0}a_k\right)^{N_f} \!\! \!\!e^{-H_0 t_f} a_1^{\dagger M} \vert 0 \rangle+\langle 0 \vert N_f \left(\sum_{k\sim M^0}a_k\right)^{N_f-1}\left(\sum_{k\sim M}a_k\right)e^{-H_0 t_f} a_1^{\dagger M} \vert 0 \rangle\right]
	\label{probability:binom}
\end{equation}
In order to write Eq.~\eqref{probability:binom} as a path integral, the evolution operator $e^{-H_0\tau_f}$ is split into product of infinitesimal evolution operators $e^{-H_0\epsilon}$, in the limit $\epsilon \to 0$. We insert identity operators $I$ for every infinitesimal evolution in terms of coherent states, $\vert z \rangle$ and their complex conjugates. The coherent state $\vert z \rangle$ and $I$ are defined as follows
\begin{align}
	\label{coh1}
	a_i \vert z \rangle &= z_i \vert z \rangle, \\
	\label{coh3}
	I &= \int \prod_i\frac{dz_i d \tilde{z_i}}{\pi}e^{-\sum_iz_i \tilde{z_i}}\vert z \rangle \langle z \vert.
\end{align}
Substituting Eqs.~\eqref{coh1} and~\eqref{coh3} in Eq.~\eqref{probability:binom}, $P_M(N_f,t_f)$ becomes
\begin{equation}
	P_M(\phi_f,\tau_f)=e^{-M\left[\frac{\tau_f}{2}+\phi_f \ln \phi_f-\phi_f\right]}\int \mathcal{D}[z_m]\mathcal{D}[\tilde{z}_m] \Big[e^{-MS_0(z_m,\tilde{z}_m)}
	+\int d\beta_fe^{-MS_1(z_m,\tilde{z}_m,\beta_f)}\Big],
\end{equation}
where $\tau_f=Mt_f$, $\phi_f=N_f/M$, and
$S_0$ and $S_1$ are actions for the zero and one gel sectors respectively,and $M\beta_f$ is the gel mass at $\tau_f$. In the no gel sector, the effective action $S_0$ takes the form
\begin{equation}
	S_0(z_m,\tilde{z}_m)= \int_{0}^{\tau_f}d\tau \sum_m \tilde{z}_m
	\left[\dot{z}_m-\sum_{k=1}^{\infty} \frac{k(m-k)}{2}z_k z_{m-k}-\frac{m^2z_m}{2M}\right]
	+1\!-\!\ln\tilde{z}_1(0) 
	-\phi_f\ln \!\!\sum_{m\sim M^0}z_m(\tau_f),
	\label{action:nogel}
\end{equation}
while the effective action for the one-gel sector is given by
\begin{equation}
	S_1(z_m,\tilde{z}_m,\beta_f)\! \!=\!\int_{0}^{\tau_f}\!\!\!d\tau \sum_m \tilde{z}_m
	\left[\dot{z}_m-\sum_{k=1}^{\infty} \frac{k(m-k)}{2}z_k z_{m-k}-\frac{m^2z_m}{2M}\right]
	+1\!-\!\ln\tilde{z}_1(0) 
	-\phi_f\ln \!\!\sum_{m\sim M^0}z_m(\tau_f)-\frac{1}{M}\ln z_{\beta_f M}(\tau_f).
	\label{action:one-gel}
\end{equation}

The two actions given by Eqs.~\eqref{action:nogel} and~\eqref{action:one-gel} can be combined into a single action $S(\{z_m,\tilde{z}_m\},\beta_f)$ given by
\begin{equation}
	S= \int_{0}^{\tau_f}d\tau \sum_m \tilde{z}_m
	\left[\dot{z}_m-\sum_{k=1}^{\infty} \frac{k(m-k)}{2}z_k z_{m-k}-\frac{m^2z_m}{2M}\right] 
	+1\!-\!\ln\tilde{z}_1(0) 
	-\phi_f\ln \!\!\sum_{m\sim M^0}z_m(\tau_f)
	-M^{-1} \ln z_{\beta_fM}(\tau_f).
\end{equation}
For fixed $\phi_f,\tau_f$, we finally minimise $S$ with respect to $\beta_f$.

\section{Asymptotics of Mallows-Riordan Polynomials}\label{1}
In this section we derive the asymptotic form of the Mallows-Riordan polynomial given by Eq.~\eqref{asym-mr} in the main text. The Mallows-Riordan polynomial $F_n(x)$ obey the recursion relation~\cite{mallows1968inversion}
\begin{equation}
	\label{recursion}
	F_n(x)=\sum_{l=1}^{n}\binom{n-1}{l-1}\sum_{i=0}^{l-1}x^i F_{l-1}(x)F_{n-l}(x), \quad \text{$n=1,2,3...$}
\end{equation}  
with the initial condition $F_0(x)=1$.
For $n=1,2,3,4,$
\begin{equation}
	\begin{split}
		&F_1(x)=1,\\
		&F_2(x)=2+x,\\
		&F_3(x)=6+6x+3x^2+x^3,\\
		&F_4(x)=24+36x+30x^2+20x^3+10x^4+4x^5+x^6.
	\end{split}
\end{equation}
It is known that~\cite{alsmeyer2023persistence}
\begin{equation}
	\begin{split}
		&F_n(1)=(n+1)^{n-1},\\
		&F_n(0)=n!.
	\end{split}
\end{equation}
The asymptotic behavior of $F_n(x)$ is known for certain limits. In the limit $n\to \infty$, keeping $x$ fixed, $F_n(x)$ is known to be~\cite{alsmeyer2023persistence}
\begin{equation}
	\frac{F_{n+1}(x)}{n!}\sim \frac{1}{z_x}\left(\frac{2}{2(1-x)z_x}\right)^n,\quad \text{$n\to \infty,$}
\end{equation}
where $z_x$ is the smallest positive solution of 
\begin{equation}
	\sum_{n=0}^{\infty}\frac{(-z)^n x^{n(n-1)/2}}{n!}=0.
\end{equation}
On the other hand, when $x\to \infty$ keeping $n$ fixed, it is straightforward to obtain from the recursion relation ~\eqref{recursion} that
\begin{equation}
	\lim_{x\to \infty}\frac{F_n(x)}{x^{\frac{n(n-1)}{2}}}=1.
\end{equation}
While the asymptotic behavior is known for $\lim_{n\to \infty}$ and $\lim_{x\to \infty}$, we are interested in the limit $n\to \infty$ and $x\to 1$, keeping $n\ln x$ finite.

For the analysis it is convenient to define,
\begin{equation}
	D_n(x)=\frac{F_n(x)}{n!}.
\end{equation}
The exponential generating function of Mallows-Riordan polynomial is given by~\cite{alsmeyer2023persistence}
\begin{equation}
	G(z)=\sum_{n\ge0}x^{n(n-1)/2}\frac{z^n}{n!},
\end{equation}
which satisfies
\begin{equation}
	\ln G(z)=\sum_{n\ge1}\frac{(x-1)^{n-1}}{n}D_{n-1}(x)\,z^n:=D(z).
	\label{generating-fn}
\end{equation}
Differentiating Eq.~\eqref{generating-fn} with respect to $z$ and equating the $z^n-$ coefficients of the resulting identity $G'(z)=D'(z)G(z)$ yields the exact relation
\begin{equation}
	x^{n(n+1)/2}
	=\sum_{q=0}^n(x-1)^{n-q}\,D_{n-q}(x)\,x^{q(q-1)/2}\frac{n!}{q!}.
	\label{exact}
\end{equation}
Fix $\mu>0$ and set
\begin{equation}
	x=e^{\mu/n},\qquad q=\lambda n,\qquad\lambda\in(0,1).
\end{equation}
Using the elementary expansions
\begin{equation}
	\begin{split}
		\ln\bigl(x^{n(n+1)/2}\bigr)&=\tfrac12\mu n+O(1),\\
		\ln\bigl((x-1)^{n-q}\bigr)&=(1-\lambda)n\ln(\mu/n)+O(1),\\
		\ln\bigl(x^{q(q-1)/2}\bigr)&=\tfrac12\mu\lambda^2 n+O(1),\\
		\ln\left(\frac{n!}{q!}\right)&=(1-\lambda)n\ln n-\lambda n\ln\lambda+(\lambda-1)n+O(\ln n)
	\end{split}
\end{equation}
together with the scaling ansatz
\begin{equation}
	\lim_{n\to\infty}\frac1n\log D_n(e^{\tau/n})=p(\tau),
\end{equation}
one finds that a generic summand on the right-hand side of Eq.~\eqref{exact}, after division by $x^{n(n+1)/2}$, has exponential rate
\begin{equation}
	r(\lambda)=K(\lambda,\mu)+\lambda p(\lambda\mu),
	\label{rate}
\end{equation}
where
\begin{equation}
	K(\lambda,\mu)
	=\lambda\ln\mu+\tfrac12\mu(\lambda^2-2\lambda)-(1-\lambda)\ln(1-\lambda)-\lambda.
	\label{rate-02}
\end{equation}
While deriving $K(\lambda,\mu)$, we perform the change of variable $\lambda\mapsto 1-\lambda$. Consequently Eq.~\eqref{exact} becomes the Laplace integral equation
\begin{equation}
	\int_0^1\exp\bigl(n\,r(\lambda)+o(n)\bigr)\,d\lambda=1.
	\label{integral}
\end{equation}
Assume the maximum of \(r(\lambda)\) is attained at an interior point $\lambda=\lambda(\mu)\in(0,1)$. Then it follows from Eq.~\eqref{integral} that
\begin{equation}
	\begin{split}
		\frac{dr(\lambda)}{d\lambda}&=0, \\
		r(\lambda)&=0. 
	\end{split}
	\label{critical}
\end{equation}
Using Eq.~\eqref{rate}, the critical-point conditions given by Eq.~\eqref{critical} can be written as
\begin{align}
	\partial_\lambda K+p(\lambda\mu)+\lambda\mu\,p'(\lambda\mu)&=0, \label{eq:stat}\\
	K(\lambda,\mu)+\lambda p(\lambda\mu)&=0.\label{eq:value}
\end{align}
Differentiate Eq.~\eqref{eq:value} with respect to $\mu$, treating $\lambda=\lambda(\mu)$. Substituting the expressions for $p$ and $p'$ from Eqs.~\eqref{eq:stat} and~\eqref{eq:value} yields
\begin{equation}
	\mu\partial_\mu K-\lambda\partial_\lambda K+K=0.
	\label{final-pde}
\end{equation}
By substituting the expression for $K$ from Eq.~\eqref{rate-02} into Eq.~\eqref{final-pde}, we obtain
\begin{equation}
	\label{eq:alg}
	\mu\lambda+\log(1-\lambda)=0,
\end{equation}
which has a unique solution for any $\mu>0$.

Set $x:=\lambda \mu$, Eq.~\eqref{eq:alg} becomes
\begin{equation}
	\ln(1-\lambda)+x=0,
\end{equation}
which implies
\begin{equation}
	\lambda=1-e^{-x}.
	\label{lam}
\end{equation}
Substituting Eq.~\eqref{lam}, together with $\ln \mu=\ln x-\ln \lambda$ into Eq.~\eqref{eq:value} yields
\begin{equation}
	p(x)=1+\frac x2-\ln x+\ln(1-e^{-x}).
\end{equation}
The final asymptotic expression is given by 
\begin{equation}
	\lim_{M \to \infty}\frac{1}{M}\ln \frac{F_M(e^{\tau /M})}{M!}=p(\tau)=1+\frac{\tau}{2}-\ln \tau+\ln \left(1-e^{-\tau}\right).
	\label{asymptotic}
\end{equation}

\begin{figure}
	\includegraphics[width=11cm]{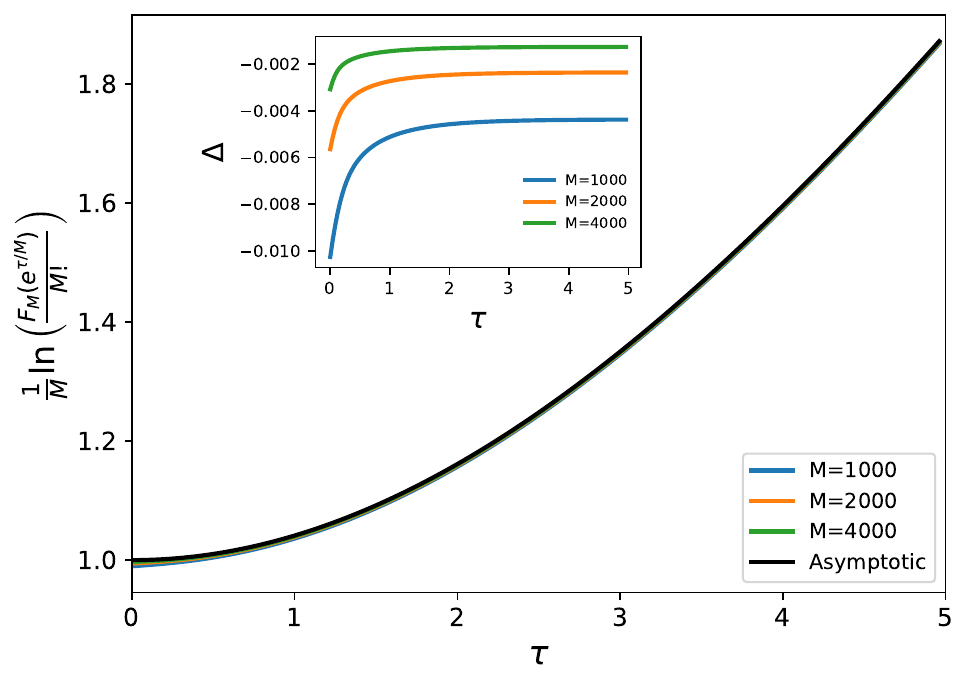}
	\caption{Comparison of the asymptotic expression for Mallows-Riordan polynomial given by Eq.~\eqref{asymptotic} with the exact value for finite $M$ obtained from the recursion relation [Eq.~\eqref{recursion}]. The inset shows the finite size correction $\Delta$, given by Eq.~\eqref{finite-size}.}
	\label{mr-asymptotic}
\end{figure}

\begin{figure}
	\includegraphics[width=11cm]{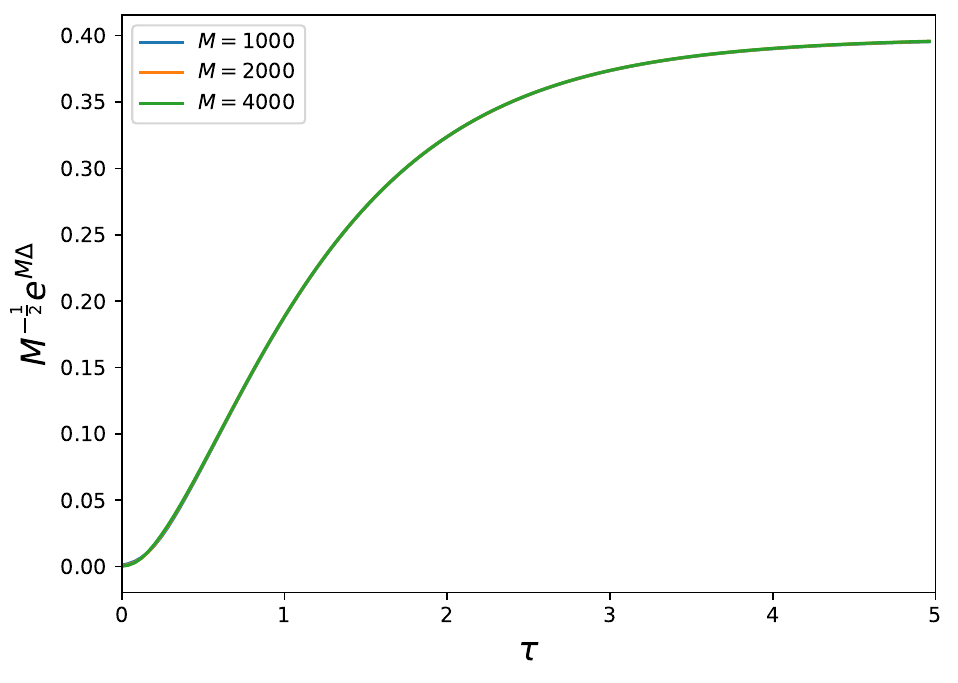}
	\caption{The quantity $M^{-\theta}e^{M\Delta}$ given by~\eqref{mr-correction} is plotted as a function of $\tau$ for different system sizes $M$, with $\theta=-1/2$.  The collapse of the curves onto a single curve confirms that the subleading correction to the asymptotic of Mallows-Riordan polynomials is $1/\sqrt{M}$.}
	\label{mr-asymptotic-correction}
\end{figure}

Figure~\ref{mr-asymptotic} compares the asymptotic expression in Eq.~\eqref{asymptotic} with the exact results obtained from the recursion relation in Eq.~\eqref{recursion}. The two agree in the large-$M$ limit; however, for finite $M$, there are finite-size corrections (see Fig.~\ref{mr-asymptotic} inset). To characterize these corrections, we define
\begin{equation}
	\Delta=\frac{1}{M}\ln\frac{F_M(e^{\tau/M})}{M!}-p(\tau).
	\label{finite-size}
\end{equation}
The leading-order asymptotic expression for the Mallows--Riordan polynomials is given by Eq.~\eqref{asymptotic}. To account for subleading corrections, we introduce a prefactor $\Gamma(M,\tau)$ through
\begin{equation}
	\frac{F_M(e^{\tau/M})}{M!}=\Gamma(M,\tau)e^{Mp(\tau)}.
\end{equation}
We assume the following form for $\Gamma(M,\tau)$:
\begin{equation}
	\Gamma(M,\tau)=M^\theta \chi(\tau).
\end{equation}
Therefore
\begin{equation}
	\label{mr-correction}
	M^{-\theta}e^{M\Delta}=\chi(\tau).
\end{equation}
For $\theta = -1/2$, the left-hand side of Eq.~\eqref{mr-correction} collapses onto a single curve for different masses (see Fig.~\ref{mr-asymptotic-correction}). Hence the final expression takes the form
\begin{equation}
	\frac{F_M(e^{\tau/M})}{M!}=e^{Mp(\tau)} \frac{\chi(\tau)}{\sqrt{M}}.
\end{equation}

\section{Solution for $z_m(\tau)$ for $m\propto M$}
\label{z-alphaM}
Using the asymptotic form of the Mallows-Riordan polynomial given by Eq.~\eqref{asymptotic}, we derive the expression for $z_m(\tau)$ for a macroscopic cluster (Eq.~\eqref{zm-gel} in the main text). Consider the solution for $z_k(\tau)$ (Eq.~\eqref{zmsolution} in the main text),
\begin{equation}
	z_m(\tau)\!=\! [M(e^{\tau/M} \!-\!1)]^{m-1} F_{m-1}(e^{\tau/M})e^{\frac{m\tau}{2M}}\frac{z_1(0)^m }{m!}.
	\label{z-sol}
\end{equation}

For a macroscopic cluster $k=\alpha M$ Eq.~\eqref{z-sol} becomes
\begin{equation}
	z_{\alpha M}(\tau)=[M(e^{\tau/M} \!-\!1)]^{\alpha M-1}
	\frac{F_{\alpha M-1}(e^{\tau/M})}{(\alpha M)!}
	e^{\frac{\alpha \tau}{2}}z_1^{\alpha M}(0).
	\label{z-sol2}
\end{equation}
Using the asymptotic expression for the Mallows--Riordan polynomial given in Eq.~\eqref{asymptotic}, together with Stirling's approximation, we find that $z_{\alpha M}(\tau)$ has the asymptotic form
\begin{equation}
	z_{\alpha M}(\tau)\sim e^{Mh(\alpha,\tau)},
	\label{z-alphaM-ansatz}
\end{equation}
where 
\begin{equation}
	h(\alpha,\tau)=\frac{\alpha^2 \tau}{2}+\alpha+\alpha \ln \left[\frac{z_1(0)}{\alpha}(1-e^{-\alpha \tau})\right].
	\label{h-alpha}
\end{equation}

\section{Determination of $z_1(0)$ from mass conservation}
\label{find-z1}
In this section, we determine the parameter $z_1(0)$ by imposing total mass conservation at the final time $\tau_f$. The mass-conservation condition reads
\begin{equation}
	\sum_{k\sim M^0} k\tilde{z}_k(\tau_f)z_k(\tau_f)=1-\beta_f,
\end{equation}
where $\beta_f$ denotes the gel fraction at the final time. Applying the boundary condition at $\tau_f$, given by Eq.~\eqref{bc} in the main text, we obtain
\begin{equation}
	\frac{\phi_f}{\displaystyle{\sum_{k\sim M^0}z_k(\tau_f)}}
	\sum_{k\sim M^0}kz_k(\tau_f)=1-\beta_f.
	\label{z10}
\end{equation}
The expression for $z_k$ is given by Eq.~\eqref{zm-sol} in the main text:
\begin{equation}
	z_k(\tau)=\frac{\tau^{k-1}k^{k-2}[z_1(0)]^k}{k!},
	\qquad k\sim M^0.
	\label{zm-sol-supp}
\end{equation}
Substituting this expression into Eq.~\eqref{z10}, we obtain
\begin{equation}
	\phi_f\sum_{k=1}^{\infty}
	\frac{\tau_f^{k-1}k^{k-1}[z_1(0)]^k}{k!}
	=(1-\beta_f)\sum_{k=1}^{\infty}
	\frac{\tau_f^{k-1}k^{k-2}[z_1(0)]^k}{k!}.
	\label{massconserve}
\end{equation}
Multiplying both sides by $\tau_f$ and introducing the variable $x=\tau_f z_1(0)$, we rewrite Eq.~\eqref{massconserve} as
\begin{equation}
	\phi_f\sum_{k=1}^{\infty}\frac{k^{k-1}}{k!}x^k
	=(1-\beta_f)\sum_{k=1}^{\infty}\frac{k^{k-2}}{k!}x^k.
	\label{z10-2}
\end{equation}
To evaluate these series, we define
\begin{equation}
	y=\sum_{k=1}^{\infty}\frac{k^{k-1}}{k!}x^k,
	\label{y-series}
\end{equation}
which corresponds to the Lambert function. This generating function satisfies $x=ye^{-y}$, with $0< y\leq1$. Using the properties of the Lambert function, the series on the right-hand side of Eq.~\eqref{z10-2} can be expressed in terms of $y$ as
\begin{equation}
	\sum_{k=1}^{\infty}\frac{k^{k-2}}{k!}x^k
	=y-\frac{y^2}{2},
	\label{z10-3}
\end{equation}
where $y$ is defined in Eq.~\eqref{y-series}.
Substituting Eqs.~\eqref{y-series} and \eqref{z10-3} into Eq.~\eqref{z10-2}, we obtain
\begin{equation}
	y\phi_f=(1-\beta_f)\left(y-\frac{y^2}{2}\right).
\end{equation}
Solving for $y$, we find
\begin{equation}
	y=\frac{2(1-\phi_f-\beta_f)}{1-\beta_f}.
	\label{eq:y}
\end{equation}
The convergence of the power series in Eq.~\eqref{y-series} requires $0<y\leq 1$. Using Eq.~\eqref{eq:y}, this condition translates into the constraint
\begin{equation}
	1-2\phi_f \leq \beta_f < 1-\phi_f.
\end{equation}
In the absence of a gel, $\beta_f=0$, and Eq.~\eqref{eq:y} reduces to $y=2(1-\phi_f)$. The convergence condition then restricts the final particle fraction to $1/2\leq\phi_f<1$.

Finally, recalling that $x=ye^{-y}$ and $x=\tau_f z_1(0)$, we obtain
\begin{equation}
	z_1(0)=
	\frac{2(1-\phi_f-\beta_f)}{(1-\beta_f)\tau_f}
	\exp\left[
	-\frac{2(1-\phi_f-\beta_f)}{1-\beta_f}
	\right],
	\quad 1-2\phi_f \leq \beta_f < 1-\phi_f.
	\label{z1}
\end{equation}
In the absence of a gel ($\beta_f=0$), this expression simplifies to
\begin{equation}
	z_1(0)=
	\frac{2(1-\phi_f)}{\tau_f}
	\exp\left[
	-2(1-\phi_f)
	\right],
	\quad \frac{1}{2} \leq \phi_f<1.
\end{equation}

\section{Solution for $\tilde{z}_m$ for  $(\phi_f,\tau_f) \in $ non-gelling regime}
\label{zm-nogel}
In this section, we solve the Euler--Lagrange (EL) equation for $\tilde{z}_m$ when $(\phi_f,\tau_f)$ lies in the non-gelling regime. The EL equation for $\tilde{z}_m$ is given by
\begin{equation}
	\frac{d\tilde{z}_m}{d\tau}
	=-\sum_{k=1}^\infty mk\tilde{z}_{m+k}z_k
	-\frac{m^2\tilde{z}_m}{2M}.
	\label{ztilde}
\end{equation}
In the absence of a gel the second term vanishes. Consequently, Eq.~\eqref{ztilde} reduces to
\begin{equation}
	\frac{d\tilde{z}_m}{d\tau}
	=-\sum_{k=1}^\infty mk\tilde{z}_{m+k}z_k.
	\label{ztildenongel}
\end{equation}
To solve Eq.~\eqref{ztildenongel}, we consider the ansatz
\begin{equation}
	\tilde{z}_m(\tau)
	=A\left[\frac{\Lambda e^{-\alpha\tau}}{z_1(0)}\right]^m.
	\label{ansatz}
\end{equation}
Substituting this ansatz into Eq.~\eqref{ztildenongel} and using the expression for $z_k$ given in Eq.~\eqref{zm-sol-supp}, we obtain
\begin{equation}
	\alpha\tau
	=\sum_{k=1}^{\infty}\frac{k^{k-1}}{k!}
	\left[\tau\Lambda e^{-\alpha\tau}\right]^k.
\end{equation}
Using the generating-function identity for the Lambert function, we can write
\begin{equation}
	\tau\Lambda e^{-\alpha\tau}
	=\alpha\tau e^{-\alpha\tau},
\end{equation}
which yields
\begin{equation}
	\alpha=\Lambda.
\end{equation}
Thus, the ansatz in Eq.~\eqref{ansatz} becomes
\begin{equation}
	\tilde{z}_m(\tau)
	=A\left[\frac{\Lambda e^{-\Lambda\tau}}{z_1(0)}\right]^m.
	\label{ansatz-02}
\end{equation}
The initial boundary condition, $\tilde{z}_1(0)z_1(0)=1$, gives
\begin{equation}
	A\Lambda=1.
\end{equation}
At the final time $\tau_f$, the boundary condition is
\begin{equation}
	\tilde{z}_m(\tau_f)
	=\frac{\phi_f}{\displaystyle\sum_{k\sim M^0}z_k(\tau_f)}.
	\label{ztilde-bc}
\end{equation}
Substituting Eqs.~\eqref{ansatz-02} and \eqref{zm-sol-supp} into Eq.~\eqref{ztilde-bc}, we obtain
\begin{equation}
	A\left[\frac{\Lambda e^{-\Lambda\tau_f}}{z_1(0)}\right]^m
	=\frac{\phi_f\tau_f}
	{\displaystyle\sum_{k=1}^{\infty}
		\frac{k^{k-2}}{k!}[\tau_f z_1(0)]^k}.
	\label{finalcondn}
\end{equation}
Since the right-hand side of Eq.~\eqref{finalcondn} is independent of $m$, the expression on the left must also be independent of $m$. This requires
\begin{equation}
	\frac{\Lambda e^{-\Lambda\tau_f}}{z_1(0)}=1,
	\label{final}
\end{equation}
or, equivalently,
\begin{equation}
	z_1(0)=\Lambda e^{-\Lambda\tau_f}.
\end{equation}
Using this condition, Eq.~\eqref{finalcondn} reduces to
\begin{equation}
	\sum_{k=1}^{\infty}
	\frac{k^{k-2}}{k!}[\tau_f z_1(0)]^k
	=\frac{\phi_f\tau_f}{A}.
	\label{findalpha}
\end{equation}
To evaluate the series, we introduce
\begin{equation}
	y=\sum_{k=1}^{\infty}
	\frac{k^{k-1}}{k!}[\tau_f z_1(0)]^k.
	\label{y-series-02}
\end{equation}
Using the standard generating-function identity, the series in Eq.~\eqref{findalpha} is equal to $y-y^2/2$. Hence,
\begin{equation}
	\frac{\phi_f\tau_f}{A}
	=y-\frac{y^2}{2}.
	\label{lambda}
\end{equation}
From Eq.~\eqref{final}, we have $z_1(0)=\Lambda e^{-\Lambda\tau_f}$. Therefore, Eq.~\eqref{y-series-02} becomes
\begin{equation}
	y=\sum_{k=1}^{\infty}
	\frac{k^{k-1}}{k!}
	\left[\Lambda\tau_f e^{-\Lambda\tau_f}\right]^k.
\end{equation}
Introducing $x=\Lambda\tau_f e^{-\Lambda\tau_f}$ and using the relation $x=ye^{-y}$, we obtain
\begin{equation}
	y=\Lambda\tau_f.
	\label{y}
\end{equation}
Finally, substituting Eq.~\eqref{y} into Eq.~\eqref{lambda} and using $A=1/\Lambda$, we find
\begin{equation}
	\Lambda=\frac{2(1-\phi_f)}{\tau_f}.
\end{equation}
Substituting this result into Eq.~\eqref{ansatz-02}, we obtain the final expression
\begin{equation}
		\tilde{z}_m(\tau)
		=\left[\frac{2(1-\phi_f)}{\tau_f}\right]^{m-1}
		\frac{\exp\!\left[-2m(1-\phi_f)\tau/\tau_f\right]}
		{z_1(0)^m}.
		\label{ztilde-final}
\end{equation}

\section{Solution of $\tilde{z}_m$ for $(\phi_f,\tau_f) \in $ gelling regime}
In Sec.~\ref{zm-nogel}, we derived the expression for \(\tilde{z}_m\) when the final conditions \((\phi_f,\tau_f)\) lie in the non-gelling regime. We now consider the case in which the final conditions lie in the gelling regime and derive the expressions for \(\tilde{z}_m\) and the gel fraction along the optimal trajectory.
\subsection{Solution of $\tilde{z}_m$ for $m \propto M$}
In this section, we derive the solution of $\tilde{z}_m$ for $m \propto M$. Start with the EL equation for $\tilde{z}_m$,
\begin{equation}
	\frac{d\tilde{z}_m}{d\tau}=-m\sum_{l=1}^{\infty} lz_l\tilde{z}_{l+m}-\frac{m^2}{2M}\tilde{z}_m.
\end{equation}
Let $m=\alpha M$,
\begin{equation}
	\frac{d\tilde{z}_{\alpha M}}{d\tau}=-\alpha M \sum_{k=1}^{\infty}kz_k\tilde{z}_{k+\alpha M}-\frac{M\alpha^2}{2}\tilde{z}_{\alpha M}.
	\label{ztilde-el}
\end{equation}
To determine the leading behavior of $z_{\alpha M}$, we use the ansatz
\begin{equation}
	\tilde{z}_{\alpha M}\sim e^{M\tilde{h}(\alpha,\tau)}.
	\label{ztilde-ansatz}
\end{equation}
Substituting Eq.~\eqref{ztilde-ansatz} into Eq.~\eqref{ztilde-el} yields
\begin{equation}
	\frac{\partial \tilde{h}}{\partial \tau}=-\alpha \sum_{k\sim M^0} kz_k e^{k\frac{\partial \tilde{h}}{\partial \alpha}}-\frac{\alpha^2}{2}.
	\label{ftilde}
\end{equation} 
Using the expression for $z_k(\tau)$ for $k\sim M^0$ (see Eq.~\eqref{zm-sol-supp}), Eq.~\eqref{ftilde} becomes
\begin{equation}
	-\frac{\tau}{\alpha}\left[\frac{\partial \tilde{h}}{\partial \tau}+\frac{\alpha^2}{2}\right]=\sum_{k\sim M^0} \left[\tau z_1(0)e^{\frac{\partial \tilde{h}}{\partial \alpha}}\right]\frac{k^{k-1}}{k!}.
	\label{ftilde2}
\end{equation}
Using the property of Lambert function, from Eq.~\eqref{ftilde2} we can write
\begin{equation}
	z_1(0) e^{\frac{\partial \tilde{h}}{\partial \alpha}}=-\frac{1}{\alpha}\left[\frac{\partial \tilde{h}}{\partial \tau}+\frac{\alpha^2}{2}\right]\exp \left(\frac{\tau}{\alpha} \left[\frac{\partial \tilde{h}}{\partial \tau}+\frac{\alpha^2}{2}\right]\right).
	\label{ftilde3}
\end{equation}

Substituting $\tilde{h}(\alpha,\tau)=-\tilde{H}(\alpha,\tau)-\alpha^2\tau/2$ into Eq.~\eqref{ftilde3} yields a partial differential equation (PDE) for $\tilde{H}(\alpha,\tau)$. Similarly, substituting the ansatz $z_{\alpha M}\sim e^{Mh(\alpha,\tau)}$ into the EL equation for $z_m$ [Eq.~\eqref{zm-el} in the main text] leads to an identical PDE for $H(\alpha,\tau)$, where $h(\alpha,\tau)=H(\alpha,\tau)+\alpha^2\tau/2$.

The PDE for $H(\alpha,\tau)$ can be solved using a Legendre transform with respect to $\tau$. Together with the boundary condition $h(0,\tau)=0$, this yields Eq.~\eqref{h-alpha}. The PDE for $\tilde{H}(\alpha,\tau)$ is subject to the analogous boundary condition $\tilde{h}(0,\tau)=0$. If the solutions are identical the $h(\alpha,\tau)+\tilde{h}(\alpha,\tau)=0$ imply that all gel mass are equally likely. Since this is not possible $\tilde{H}$ should be different. Since both functions satisfy the same PDE and boundary condition, their difference must arise from the nature of the solution. In particular, the Legendre-transform approach used to obtain $h(\alpha,\tau)$ may not be applicable to $\tilde{h}(\alpha,\tau)$. This suggests that $\tilde{h}(\alpha,\tau)$ may have a different dependence on $\tau$, possibly including a term linear in $\tau$. Motivated by this observation, we introduce the following ansatz:
\begin{equation}
	\tilde{h}(\alpha,\tau)=\tau\tilde{I}(\alpha)+\tilde{J}(\alpha).
\end{equation}
Substituting this ansatz into Eq.~\eqref{ftilde3} yields
\begin{equation}
	z_1(0) \exp \left[\tau\frac{\partial \tilde{I}}{\partial \alpha}+\frac{\partial \tilde{J}}{\partial \alpha}\right]=-\frac{1}{\alpha} \left[\tilde{I}+\frac{\alpha^2}{2}\right] \exp \left(\frac{\tau}{\alpha} \left[\tilde{I}+\frac{\alpha^2}{2}\right]\right)
	\label{ftilde4}
\end{equation}
Equation ~\eqref{ftilde4} is valid for all $\tau$, therefore $\tau-$dependence must match on both sides, leading to the following differential equations satisfied by $\tilde{I}$ and $\tilde{J}$,
\begin{eqnarray}
		\label{itilde}
	\frac{\partial \tilde{I}}{\partial \alpha}&=& \frac{1}{\alpha} \left[\tilde{I}+\frac{\alpha^2}{2}\right]\\
	z_1(0) e^{\frac{\partial \tilde{J}}{\partial \alpha}}&=&-\frac{1}{\alpha}\left[\tilde{I}+\frac{\alpha^2}{2}\right]
	\label{jtilde}
\end{eqnarray}
Solving Eq.~\eqref{itilde} gives
\begin{equation}
	\tilde{I}(\alpha)=\frac{\alpha^2}{2}-\alpha C,
	\label{itilde-sol}
\end{equation}
where $C$ is the integration constant. Substitute  Eq.~\eqref{itilde-sol} into Eq.~\eqref{jtilde}, and solve for $\tilde{J}$ yields,
\begin{equation}
	\tilde{J}(\alpha)=(C-\alpha)-(C-\alpha)\ln (C-\alpha)-\alpha \ln z_1(0)+C',
	\label{jtilde-sol}
\end{equation}
where $C'$ is the integration constant. Putting together Eq.~\eqref{itilde-sol} and Eq.~\eqref{jtilde-sol}, finally we get
\begin{equation}
	\tilde{h}(\alpha,\tau)=\frac{\alpha^2 \tau}{2}-\alpha \tau C-(C-\alpha)\ln (C-\alpha)-\alpha-\alpha \ln z_1(0)+C+C'.
	\label{htilde-sol}
\end{equation}
We assume that the limits of gel mass going to zero and sol mass going to infinity coincide. Accordingly, taking the limit $\alpha\to 0$ in Eq.~\eqref{htilde-sol}, and using Eq.~\eqref{ztilde-final}, we get the condition $\tilde{h}(0,\tau)=0$. This yields
\begin{equation}
	C'=C\ln C-C.
\end{equation}
Substituting this relation into Eq.~\eqref{htilde-sol}, we obtain
\begin{equation}
	\tilde{h}(\alpha,\tau)=\frac{\alpha^2 \tau}{2}  - C \ln\frac{C - \alpha}{C}  +\alpha \ln\frac{C-\alpha }{z_1(0) e^{1+\tau C}},
	\label{htilde}
\end{equation}
where the integration constant $C$ is determined in Sec.~\ref{sec:gel-mass}.

\subsection{Calculation of gel mass along the optimal trajectory}
\label{sec:gel-mass}
In this section, we derive the gel mass along the optimal trajectory. For a macroscopic gel particle of mass $m=\alpha M$, the distribution $n_{\alpha M}=\tilde{z}_{\alpha M}z_{\alpha M}$ scales as $n_{\alpha M} \sim e^{M g(\alpha,\tau)}$. 
From Eqs.~\eqref{h-alpha} and~\eqref{htilde},  $g(\alpha,\tau)=h(\alpha,\tau)+\tilde{h}(\alpha,\tau)$ takes the form
\begin{equation}
	g(\alpha,\tau)=\alpha^{2}\tau-\alpha\tau C-(C-\alpha)\ln(C-\alpha)-\alpha\ln \alpha+\alpha \ln(1-e^{-\alpha \tau})+C\ln C,
	\label{g-atypical}
\end{equation}
If $g(\alpha,\tau) > 0$, then $n_{\alpha M}$ would diverge as $M \to \infty$, which is physically inadmissible. Since there is exactly one gel particle of mass $\beta^*$, the function $g(\alpha,\tau)$ should satisfy
\begin{equation}
	\label{gel-condition2}
	\frac{dg}{d\alpha}\Big\vert_{\alpha=\beta^*}=0.
\end{equation}
The condition $(dg/d\alpha)_{\beta^*}$ then becomes
\begin{equation}
	2\beta^*\tau-\tau C+\ln (C-\beta^*)-\ln \beta^*+\ln (1-e^{-\beta^*\tau})+\frac{\beta^*\tau e^{-\beta^*\tau}}{1-e^{-\beta^*\tau}}=0.
	\label{gel-atyp}
\end{equation}
Let $\beta^*=C\tilde{\beta}^*$ and $\tau=\tilde{\tau}/C$, such that $\beta^* \tau=\tilde{\beta}^* \tilde{\tau}$. Equation~\eqref{gel-atyp} then becomes
\begin{equation}
	2\tilde{\beta}^*\tilde{\tau}-\tilde{\tau}+\ln(1-\tilde{\beta}^*)-\ln \tilde{\beta}^*+\ln(1-e^{-\tilde{\beta}^*\tilde{\tau}})+\frac{\tilde{\beta}^*\tilde{\tau} e^{-\tilde{\beta}^*\tilde{\tau}}}{1-e^{-\tilde{\beta}^*\tilde{\tau}}}=0.
	\label{gel-atyp2}
\end{equation}
To obtain the solution for $\tilde{\beta}^*$ from Eq.~\eqref{gel-atyp2}, we make use of the known result for the typical gel fraction. We begin by considering Lushnikov's exact solution for the typical mean mass distribution~\cite{lushnikov2004sol},
\begin{equation}
	n^{\mathrm{typ}}_m=\binom{M}{m}e^{(m^2-2mM+m)\tau/2M}\left(e^{\tau/M}-1\right)^{m-1}F_{m-1}(e^{\tau/M}).
	\label{lushnikov-dist}
\end{equation}
In the large-$M$ limit, setting $m=\alpha M$ and employing the asymptotic form of the Mallows--Riordan polynomials given in Eq.~\eqref{asymptotic}, we obtain $n^{\mathrm{typ}}_{\alpha M}\sim e^{Mg_{\mathrm{typ}}(\alpha,\tau)}$, where
\begin{equation}
	g_{\mathrm{typ}}(\alpha,\tau)=\alpha^2\tau+\alpha \ln \left(\frac{1-e^{-\alpha \tau}}{\alpha}\right)-\alpha \tau-(1-\alpha)\ln(1-\alpha).
	\label{dist-typ}
\end{equation}
The condition $\left(dg/d\alpha\right)_{\beta^*}=0$ then yields
\begin{equation}
	2\beta^*\tau-\tau+\ln(1-\beta^*)-\ln \beta^*+\ln \left(1-e^{-\beta^*\tau}\right)+\frac{\beta^*\tau e^{-\beta^*\tau}}{1-e^{-\beta^*\tau}}=0.
	\label{gel-typical}
\end{equation}
The solution of Eq.~\eqref{gel-typical} is known to be~\cite{lushnikov2004sol}
\begin{equation}
	\beta^*=1+\frac{1}{\tau}W_0(-\tau e^{-\tau}).
	\label{gel-typ-final}
\end{equation}
Comparing Eqs.~\eqref{gel-atyp2} and~\eqref{gel-typical}, we observe that they have identical mathematical structures, with $\tilde{\beta}^*$ and $\tilde{\tau}$ in Eq.~\eqref{gel-atyp2} playing the roles of $\beta^*$ and $\tau$, respectively, in Eq.~\eqref{gel-typical}. We can therefore infer the corresponding solution for $\tilde{\beta}^*$ as
\begin{equation}
	\tilde{\beta}^*=1+\frac{1}{\tilde{\tau}} W_0(-\tilde{\tau} e^{-\tilde{\tau}}).
	\label{beta-tilde}
\end{equation}
Consequently, the gel fraction along the instanton trajectory is given by
\begin{equation}
	\beta^*=C+\frac{1}{\tau}W_0(-C\tau e^{-C\tau}).
	\label{gel-atyp-final}
\end{equation}

The constant $C$ can be expressed in terms of the final gel mass $\beta_f^*$. Noting that $\beta_f^*=\beta^*(\tau_f)$, we evaluate Eq.~\eqref{gel-atyp-final} at $\tau=\tau_f$ to obtain
\begin{equation}
	\beta_f^*=C+\frac{1}{\tau_f}W_0(-C\tau_f e^{-C\tau_f}).
	\label{betaf-01}
\end{equation}
Rearranging Eq.~\eqref{betaf-01}, we have
\begin{equation}
	W_0(-C\tau_f e^{-C\tau_f})=(\beta_f^*-C)\tau_f.
	\label{betaf-02}
\end{equation}
Using the defining property of the Lambert $W$ function, $W_0(x)e^{W_0(x)}=x$, Eq.~\eqref{betaf-02} can be rewritten as
\begin{equation}
	-C\tau_f e^{-C\tau_f}=(\beta_f^*-C)\tau_f e^{(\beta_f^*-C)\tau_f}.
	\label{C-relation}
\end{equation}
Solving this relation for $C$, we obtain
\begin{equation}
	C=\frac{\beta_f^*}{1-e^{-\beta_f^*\tau_f}},
	\label{C-final}
\end{equation}
where $\beta_f^*$ is fixed by the minimization condition for the action, given by Eq.~\eqref{betaf} in the main text.

Setting $C=1$ in Eqs.~\eqref{g-atypical} and~\eqref{gel-atyp-final}, we recover the known typical results given by Eqs.~\eqref{dist-typ} and~\eqref{gel-typ-final}, respectively.

\subsection{Solution of $\tilde{z}_m$ for $m\propto M^0$}
\label{sec:ztilde-sol}
In this section, we derive the solution for $\tilde{z}_m$ for $m \propto M^0$ where $(\phi_f,\tau_f)$ belongs to the gelling regime. Start with the Euler--Lagrange equation for $\tilde{z}_m$
\begin{equation}
	\frac{d\tilde{z}_m}{d\tau}=-m\sum_{k=1}^{\infty} kz_k\tilde{z}_{k+m}-\frac{m^2}{2M}\tilde{z}_m.
	\label{zmtilde}
\end{equation}
We first note that $m \sim M^0$, which allows us to discard the second term in Eq.~\eqref{zmtilde}. We then separate the first term into sol and gel components. Eq.~\eqref{zmtilde} then becomes
\begin{equation}
	\frac{d\tilde{z}_m}{d\tau}=-m\sum_{k\sim M^0}kz_k \tilde{z}_{k+m}-m\sum_{k\sim M}kz_k \tilde{z}_{k+m}
	\label{zmtilde2}
\end{equation}
Using the asymptotic forms $z_k \sim e^{M h(\alpha,\tau)}$ and $\tilde{z}_k \sim e^{M \tilde{h}(\alpha,\tau)}$, with $\alpha = k/M$, in the second term of Eq.~\eqref{zmtilde2}, we obtain
\begin{equation}
	\frac{d\tilde{z}_m}{d\tau}=-m\sum_{k\sim M^0}kz_k \tilde{z}_{k+m}-m\sum_{k\sim M}k e^{Mh(\alpha)}e^{M\tilde{h}(\alpha+\frac{m}{M})}.
	\label{zmtilde3}
\end{equation}
Taylor expanding $\tilde{h}(\alpha+\frac{m}{M})$, Eq.~\eqref{zmtilde3} becomes
\begin{equation}
	\frac{d\tilde{z}_m}{d\tau}=-m\sum_{k\sim M^0}kz_k \tilde{z}_{k+m}-m\sum_{k\sim M}ke^{Mh(\alpha,\tau)}e^{M\tilde{h}(\alpha,\tau)}e^{m\frac{\partial \tilde{h}}{\partial \alpha}}.
	\label{zmtilde4}
\end{equation}
Since $\sum_{k\sim M} kz_k(\tau) \tilde{z}_k(\tau) = \beta^*(\tau)$, which represents the gel mass at time $\tau$, the second term in the right-hand side of Eq.~\eqref{zmtilde4} is dominated by the contribution at $\alpha=\beta^*$. We therefore obtain
\begin{equation}
	\frac{d\tilde{z}_m}{d\tau}=-m\sum_{k\sim M^0}kz_k \tilde{z}_{k+m}-m\beta^* e^{m\frac{\partial \tilde{h}}{\partial \alpha}\big\vert_{\beta^*}}
	\label{zmtilde5}
\end{equation}
From the expression for $\tilde{h}(\alpha,\tau)$ given by Eq.~\eqref{htilde}
\begin{equation}
	\frac{\partial \tilde{h}}{\partial \alpha} \Bigg \vert_{\beta^*}=(\beta^*- C)\tau+\ln (C-\beta^*)-\ln z_1(0).
	\label{ftilde-eqn1}
\end{equation}
Substituting for $\beta^*$ from Eq.~\eqref{gel-atyp-final}, we obtain
\begin{equation}
	\frac{\partial \tilde{h}}{\partial \alpha} \Bigg \vert_{\beta^*}=W_0(-C\tau e^{-C\tau})+\ln \left(-\frac{W_0(-C\tau e^{-C\tau})}{\tau}\right)-\ln z_1(0).
	\label{ftilde-eqn2}
\end{equation}
Applying the Lambert function identity $\ln W_0(x)+W_0(x)=\ln x$ then yields
\begin{equation}
	\frac{\partial \tilde{h}}{\partial \alpha} \Bigg \vert_{\beta^*}=\ln \left(\frac{C}{z_1(0)}\right)-C\tau.
	\label{ftilde-eqn3}
\end{equation}
Substituting Eq.~\eqref{ftilde-eqn3} into Eq.~\eqref{zmtilde5}, we obtain
\begin{equation}
	\frac{d\tilde{z}_m}{d\tau}=-m \sum_{k\sim M^0}kz_k \tilde{z}_{m+k}-m\beta^* \left[\frac{C e^{-C\tau}}{z_1(0)}\right]^m .
	\label{zmtilde6}
\end{equation}
Using the following ansatz for $\tilde{z}_m$,
\begin{equation}
	\tilde{z}_m(\tau)=\left[\frac{Ce^{-C\tau}}{z_1(0)}\right]^m+\tilde{w}_m(\tau),
\end{equation}
Eq.~\eqref{zmtilde6} becomes
\begin{equation}
	-mC\left[\frac{Ce^{-C\tau}}{z_1(0)}\right]^m+\frac{d\tilde{w}_m}{d\tau}=-m\left[\frac{Ce^{-C\tau}}{z_1(0)}\right]^m\sum_{k\sim M^0}kz_k \left[\frac{Ce^{-C\tau}}{z_1(0)}\right]^k-m\sum_{k\sim M^0}kz_k\tilde{w}_{k+m}-m\beta^* \left[\frac{C e^{-C\tau}}{z_1(0)}\right]^m .
	\label{wtilde1}
\end{equation}
Using Eq.~\eqref{zm-sol-supp} for $z_k$ with $k\sim M^0$ in Eq.~\eqref{wtilde1} gives
\begin{equation}
	-mC\left[\frac{Ce^{-C\tau}}{z_1(0)}\right]^m+\frac{d\tilde{w}_m}{d\tau}=-\frac{m}{\tau}\left[\frac{Ce^{-C\tau}}{z_1(0)}\right]^m\sum_{k\sim M^0}(C\tau e^{-C\tau})^k \frac{k^{k-1}}{k!}-m\sum_{k\sim M^0}kz_k\tilde{w}_{k+m}-m\beta^* \left[\frac{C e^{-C\tau}}{z_1(0)}\right]^m.
	\label{wtilde2}
\end{equation}
The first summation on the right-hand side of Eq.~\eqref{wtilde2} can be expressed in terms of the Lambert-$W$ function, yielding
\begin{equation}
	-mC\left[\frac{Ce^{-C\tau}}{z_1(0)}\right]^m+\frac{d\tilde{w}_m}{d\tau}=\frac{m}{\tau}\left[\frac{Ce^{-C\tau}}{z_1(0)}\right]^m W_0(-C\tau e^{-C\tau})-m\sum_{k\sim M^0}kz_k\tilde{w}_{k+m}-m\beta^* \left[\frac{C e^{-C\tau}}{z_1(0)}\right]^m.
	\label{wtilde3}
\end{equation}
Using the expression for gel fraction given by Eq.~\eqref{gel-atyp-final} to eliminate the Lambert function in Eq.~\eqref{wtilde3}, we obtain
\begin{equation}
	-mC\left[\frac{Ce^{-C\tau}}{z_1(0)}\right]^m+\frac{d\tilde{w}_m}{d\tau}=m\left[\frac{Ce^{-C\tau}}{z_1(0)}\right]^m(\beta^*-C)-m\sum_{k\sim M^0}kz_k\tilde{w}_{k+m}-m\beta^* \left[\frac{C e^{-C\tau}}{z_1(0)}\right]^m.
	\label{wtilde4}
\end{equation}
Equation~\eqref{wtilde4} then simplifies to
\begin{equation}
	\frac{d\tilde{w}_m}{d\tau}=-m\sum_{k\sim M^0}kz_k\tilde{w}_{k+m}.
	\label{wtilde5}
\end{equation}
Equation~\eqref{wtilde5} has the same form as Eq.~\eqref{ztildenongel}, hence we use a similar ansatz:
\begin{equation}
	\tilde{w}_m=B \left[\frac{\Lambda e^{-\alpha \tau}}{z_1(0)}\right]^m.
	\label{wtilde-ansatz}
\end{equation}
Substituting Eq.~\eqref{wtilde-ansatz} into Eq.~\eqref{wtilde5} yields
\begin{equation}
	-m\alpha B \left[\frac{\Lambda e^{-\alpha \tau}}{z_1(0)}\right]^m=-mB\left[\frac{\Lambda e^{-\alpha \tau}}{z_1(0)}\right]^m \sum_{k\sim M^0} kz_k \left[\frac{\Lambda e^{-\alpha \tau}}{z_1(0)}\right]^k.
	\label{wtilde6}
\end{equation}
Using the expression for $z_k$ from Eq.~\eqref{zm-sol-supp}, Eq.~\eqref{wtilde6} reduces to
\begin{equation}
	\alpha \tau=\sum_{k\sim M^0}(\Lambda \tau e^{-\alpha \tau})^k \frac{k^{k-1}}{k!}.
\end{equation}
The Lambert function identity allows us to write
\begin{equation}
	\tau \Lambda e^{-\alpha \tau}=\alpha \tau e^{-\alpha \tau},
\end{equation}
which implies $\alpha=\Lambda$. Consequently, the final expression for $\tilde{w}_m(\tau)$ takes the form
\begin{equation}
	\tilde{w}_m(\tau)=B \left[\frac{\Lambda e^{-\Lambda \tau}}{z_1(0)}\right]^m,
\end{equation}
and hence $\tilde{z}_m(\tau)$ is given by
\begin{equation}
	\tilde{z}_m(\tau)=\left[\frac{Ce^{-C\tau}}{z_1(0)}\right]^m+B \left[\frac{\Lambda e^{-\Lambda \tau}}{z_1(0)}\right]^m,\quad m\sim M^0,
	\label{zmtilde-sol}
\end{equation}
which is given by Eq.~\eqref{ztilde-sol} in the main text.

So far, our calculations have introduced three unknown constants: $C$, $\Lambda$, and $B$. These can be determined by imposing boundary conditions given by Eq.~\eqref{bc} in the main text. Evaluating Eq.~\eqref{zmtilde-sol} at $\tau=0$ gives
\begin{equation}
	\tilde{z}_1(0)=\frac{C+B\Lambda}{z_1(0)}.
\end{equation}
The boundary condition at $\tau=0$ requires $\tilde{z}_1(0)z_1(0)=1$, which implies
\begin{equation}
	B=\frac{1-C}{\Lambda}.
	\label{CB}
\end{equation}
The boundary condition at $\tau_f$ is given by
\begin{equation}
	\tilde{z}_m(\tau_f)=\frac{\phi_f}{\sum_{k\sim M^0}z_k(\tau_f)}.
	\label{bc-final}
\end{equation}
From Eq.~\eqref{bc-final}, we note that $\tilde{z}_m(\tau_f)$ is independent of $m$. Applying this condition to Eq.~\eqref{zmtilde-sol} at $\tau=\tau_f$ yields the relation
\begin{equation}
	\label{z1-01}
	z_1(0)=C e^{-C\tau_f}=\Lambda e^{-\Lambda \tau_f}
\end{equation}
Using the expression for $z_1(0)$ from Eq.~\eqref{z1} with Eq.~\eqref{z1-01} yields
\begin{equation}
	C\tau_f e^{-C\tau_f}=\frac{2(1-\phi_f-\beta_f^*)}{(1-\beta_f^*)}\exp \left[-\frac{2(1-\phi_f-\beta_f^*)}{(1-\beta_f^*)}\right],
	\label{bc-final2}
\end{equation}
where $\beta_f^*$ is given by Eq.~\eqref{gel-atyp-final} evaluated at $\tau=\tau_f$. The general solution to Eq.~\eqref{bc-final2} is given by
\begin{equation}
	-\frac{2(1-\beta_f^*-\phi_f)}{(1-\beta_f^*)}=W_0(-C\tau_f e^{-C\tau_f}),
	\label{bc-final3}
\end{equation}
From Eq.~\eqref{z1-01}, we have
\begin{equation}
	-C\tau_f e^{-C\tau_f}=-\Lambda \tau_f e^{-\Lambda \tau_f}.
\end{equation}
Using the Lambert function identity, we obtain
\begin{equation}
	\Lambda=-\frac{1}{\tau_f} W_0(-C\tau_f e^{-C\tau_f}).
	\label{lambda-final}
\end{equation}
Using Eqs.~\eqref{C-final} and~\eqref{gel-atyp-final}, we express $\Lambda$ in terms of the final gel fraction:
\begin{equation}
	\Lambda=\frac{\beta_f^*}{e^{\beta_f^*\tau_f}-1}.
\end{equation}
Thus the final expression for $\tilde{z}_m$ given by Eq.~\eqref{zmtilde-sol} depends only on the constant $C$, which is fixed by the final gel fraction $\beta_f^*$ through Eq.~\eqref{C-final}.

\section{Simulation details}
We validate the mass distribution and instanton trajectories obtained from Eq.~\eqref{distribution} in the main text against Monte Carlo simulations. Starting from a monodisperse initial condition with total mass $M=1000$, we evolve the system up to a final scaled time $\tau_f=1.46$, for which the typical particle fraction is $\phi_{\mathrm{typ}}=0.3$. To investigate the instanton trajectory for fixed $\phi_f$, we focus on three final particle fractions, $\phi_f=0.24,0.3$ and $0.36$, on either side of the typical value.

For each trajectory, we record the time evolution of the particle density $\rho(\tau)$, monomer density $n_1(\tau)$, and dimer density $n_2(\tau)$ and the mass distribution $n_m$ at fixed sampling times. We then compute their averages over the subsets of trajectories corresponding to the three prescribed final particle fractions, $\phi_f=0.24$, $0.3$, and $0.36$. Out of the $10^8$ independent trajectories, $10745$, $2007358$, and $35031$ trajectories, respectively, corresponded to these three values of $\phi_f$. As shown in Fig.~\ref{mass_dist}(a), (b), and (c) of the main text, the simulation results are in excellent agreement with the analytical predictions.

We further validate the theoretical mass distribution by considering $\phi_f=0.24$ at $\tau_f=1.46$. We measure the average mass distribution at three different times: $\tau=\tau_c/2$, $\tau=\tau_c$, and $\tau=\tau_f$. The resulting simulation data show excellent agreement with the analytical predictions, as demonstrated in Fig.~\ref{mass_dist}(d) of the main text. At time $\tau=\tau_f$, a gel particle exists and its mass is in agreement with our theoretical prediction.
%